\pdfoutput=1
\documentclass[sigconf, nonacm]{acmart}

\usepackage{booktabs}
\usepackage{array}
\usepackage{xcolor}
\usepackage{enumitem}

\hypersetup{
  pdfauthor={Yate Ge, Yueran Qi, Weiwei Guo},
  pdftitle={Towards Physical Self-Augmentation in Agentic Robots: Artifact Creation for Everyday Interaction},
  pdfkeywords={Agentic Robotics, Physical Self-Augmentation, Artifact Creation, Create-to-Use, Everyday Human-Robot Interaction}
}

\begin{document}

\title{Towards Physical Self-Augmentation in Agentic Robots: Artifact Creation for Everyday Interaction}

\author{Yate Ge}
\affiliation{%
  \institution{Tongji University}
  \city{Shanghai}
  \country{China}
}
\email{geyate@tongji.edu.cn}

\author{Yueran Qi}
\affiliation{%
  \institution{Grinnell College}
  \city{Grinnell}
  \state{Iowa}
  \country{United States}
}
\email{qisarah@grinnell.edu}

\author{Weiwei Guo}
\authornote{Corresponding author.}
\affiliation{%
  \institution{Tongji University}
  \city{Shanghai}
  \country{China}
}
\email{weiweiguo@tongji.edu.cn}

\begin{abstract}
Agentic robots are beginning to improve their own behaviors and even their hardware for predefined tasks, but the bodies of robots deployed in everyday settings stay as shipped, limiting how they adapt to the situations and personal needs of daily life. We introduce \emph{physical self-augmentation via artifact creation}, in which a deployed agentic robot works with users to create removable external physical artifacts tailored to situated needs and its own body. Because the robot designs each artifact against its own body model, the design process itself gives it a starting point for using the artifact. We articulate three principles for this concept: situated creation, co-creation with users, and create-to-use. We walk through an envisioned scenario and present an early proof-of-concept demonstration on a domestic service robot: a Creator Mode agent skill, with artifacts printed and mounted on the robot and further examples rendered on the robot model. We close with the limitations of this early work and our plans to study how real households take part in physical co-creation and how it shapes the way they live with and relate to robots in the home.
\end{abstract}

\begin{CCSXML}
<ccs2012>
 <concept>
  <concept_id>10003120.10003121.10003124</concept_id>
  <concept_desc>Human-centered computing~Interaction paradigms</concept_desc>
  <concept_significance>500</concept_significance>
 </concept>
 <concept>
  <concept_id>10010520.10010553.10010554</concept_id>
  <concept_desc>Computer systems organization~Robotics</concept_desc>
  <concept_significance>500</concept_significance>
 </concept>
</ccs2012>
\end{CCSXML}

\ccsdesc[500]{Human-centered computing~Interaction paradigms}
\ccsdesc[500]{Computer systems organization~Robotics}

\keywords{Agentic Robotics, Physical Self-Augmentation, Artifact Creation, Create-to-Use, Everyday Human--Robot Interaction}

\begin{teaserfigure}
  \centering
  \includegraphics[width=\textwidth]{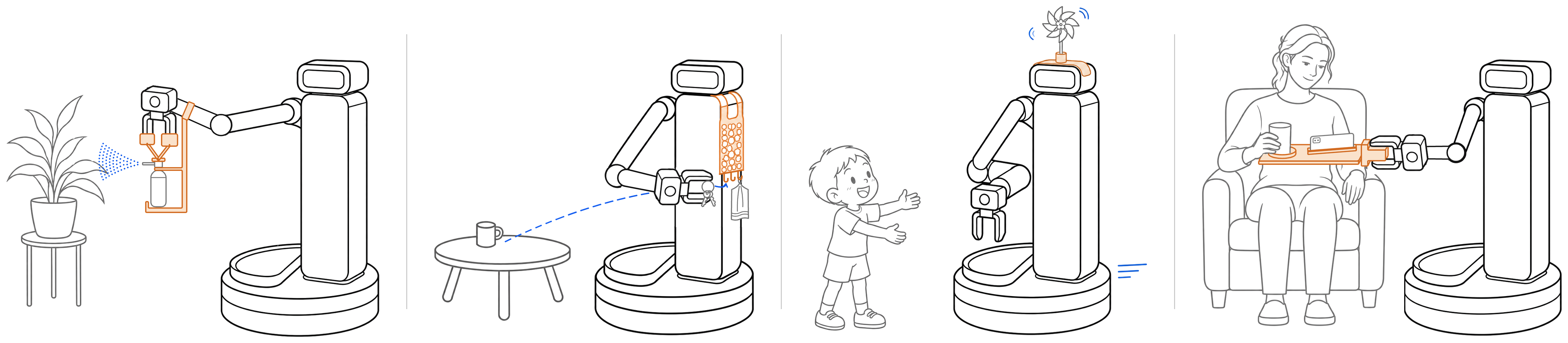}
  \caption{\emph{Physical self-augmentation via artifact creation}, envisioned in a household: an agentic robot creates external artifacts (orange) for everyday needs and uses them in daily life. From left to right: a spray-bottle sleeve for watering plants, a torso side hanger for towels and keys, a head-top pinwheel mount for play, and a phone-and-cup stand with a handle shaped to fit the gripper, which the robot holds steady and level.}
  \Description{Four clean line drawings of the same wheeled robot with an arm, drawn in black, with the created artifacts drawn in orange, motion cues in blue, and people and furniture in grey. First, the robot's gripper points down above a spray bottle near a potted plant; an orange frame clamped to the forearm holds the bottle, orange caps on the two fingers connect through two links to a plate on the bottle's pump head so that closing the fingers presses the pump, and blue dots show mist reaching the leaves. Second, an orange perforated hanger hangs on the side of the robot's torso, and a towel hangs by its loop on one of the three hooks; a dashed line runs from a coffee table to the robot's two-finger gripper, which holds a key ring, and a short arrow points from the key ring to an empty hook. Third, the robot drives toward a cheering child, with short blue speed lines behind its base, while a pinwheel held by an orange mount on top of its head spins. Fourth, a person sits in an armchair facing the viewer, and the robot stands at the person's side and holds a long orange stand level across the person's front, with its long side toward the person; the robot's two fingers clamp a handle at one end of the stand that is shaped to fit between them. On the stand, a cup stands in a ring and a phone leans in a slot in landscape orientation, side by side in front of the person, with the phone's screen facing the person; the person looks down at the phone and holds the cup. Thin grey vertical rules separate the four drawings.}
  \label{fig:teaser}
\end{teaserfigure}

\maketitle

\section{Introduction}
\emph{Agentic robots}, in which a reasoning agent built on foundation models orchestrates perception and motion primitives through an embodied control layer (harness)~\cite{gridrobotics2026envisioning}, could take on the open-ended needs of everyday life: needs that arise from each household's routines, objects, and wishes rather than from predefined tasks. Imagine such a robot living with a family (Fig.~\ref{fig:teaser}). The family asks it to mist the houseplants every morning, while an empty spray bottle sits idle nearby. A child wants it to join a chase around the living room. In the evening, someone settles into an armchair to watch a video on a phone with a cup of tea at hand. None of these is a task the robot was shipped for. A robot able to create physical artifacts for its own body could meet these needs: a sleeve that turns the idle bottle into a sprayer its gripper can operate, a pinwheel mount that spins on its head as it races the child, and a stand it holds level so that the phone and cup rest in front of the person. With the family reviewing each design, the robot would then use these artifacts in daily life, opening new uses and experiences for the household.

\begin{figure}[t]
  \centering
  \includegraphics[width=\columnwidth]{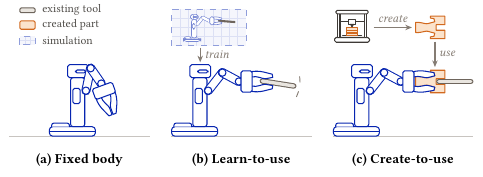}
  \caption{Paradigms for an agentic robot. (a)~Its body stays as it left the factory. (b)~It plans or learns to use an existing tool. (c)~It designs an artifact for its own body, has it fabricated or sourced, and uses it.}
  \Description{Three columns of line icons without frames, each robot standing on a light ground line, with captions below. A legend at the top left marks a grey bar as an existing tool, an orange block as a created part, and a dashed grid as simulation. (a) A wheeled robot with an arm, its two-finger gripper closed, nothing else. (b) A small grid inset of a simulated robot holding a rod, with a downward arrow labeled train to the real robot; its fingers pinch a grey rod only at their tips, and the rod droops with small wobble marks at its end. (c) A 3D printer icon printing an orange part, with an arrow labeled create that points to an orange adapter, and a downward arrow labeled use to the same robot, whose fingers sit snugly inside the orange adapter while the grey rod is inserted straight into a socket in the adapter.}
  \label{fig:paradigm}
\end{figure}

In practice, today's agentic robots can write policy code~\cite{liang2023code}, accumulate reusable skills~\cite{sear2026}, and refine their harnesses and policies from experience~\cite{physicalrsi2026}: they are beginning to improve their own behaviors. Their bodies, however, largely stay as they left the factory (Fig.~\ref{fig:paradigm}a).

When a task exceeds this fixed body, prior work has mostly turned to tool use or hardware redesign. A robot can plan or learn to use objects and tools at hand (Fig.~\ref{fig:paradigm}b)~\cite{xu2023robotool,swapbot2026}, or a design pipeline can generate gripper fingers, tools, and added mechanisms that do what the original body cannot or does poorly~\cite{liu2023tool,ha2021fit2form,lin2025robotsmith,gao2025vlmgineer,fay2026l2d}, up to whole morphologies searched in simulation~\cite{wang2026autorobotist}. An agent can even redesign its own hardware in response to its failed attempts, including printed sleeves for a physical gripper~\cite{yang2026hardwarersi}. All of these start from a predefined task and measure success on that task.

Robots in everyday life face a different situation. In homes and other shared spaces, people customize robots to fit their own needs and routines. Households living with a Roomba personalized its appearance, and shared customization called for decorations that were easy to remove~\cite{sung2009pimp}; owners also made or sourced accessories for social robots such as AIBO and LOVOT~\cite{joshi2025accessories}. Yet such user-driven customization depends on what people can make or find themselves, and these accessories stayed disconnected from the robot's perception and behaviors~\cite{joshi2025accessories}, so they did not expand what the robot could do. Meanwhile, researchers have built tools and kits that turn everyday objects into robotic devices in their own right~\cite{li2019robiot,arabi2022augmenting,mejiatrebejo2026peri} or offered building-block toolkits for exploring robot form~\cite{chen2026modular,koike2026morphology}, rather than letting a deployed robot extend its own body in use. Expanding a deployed robot's capabilities still typically requires designers and developers~\cite{ma2019design}. End-user development lowers this barrier for behavior, letting people compose programs from a robot's existing functions through language or visual blocks~\cite{karli2024alchemist,gargioni2024integrating,sato2026roboblocks}, but it stops at programming existing hardware.

\looseness=-1 Agentic robots make a further step possible. In programming, people already build applications through conversation with coding agents, a practice known as \emph{vibe coding}: they state goals, review and test what the AI generates, and refine their intent over repeated rounds, while the AI writes most of the code~\cite{sarkar2025vibe}. An agentic robot holds comparable ingredients for its own body: a machine-readable description of that body~\cite{gridrobotics2026envisioning}, growing reasoning ability to design against it~\cite{lin2025robotsmith,gao2025vlmgineer}, and the capabilities to act. Such a robot could therefore create physical extensions for itself in daily use: users say what they need and give feedback on the design, while the robot designs the artifact, has it fabricated or sourced, and derives a skill for using it (Fig.~\ref{fig:paradigm}c). From an HRI perspective, this creation starts from the situations of daily life and the personal needs of the people the robot lives with, rather than from a predefined task. Printed add-ons already let a robot arm operate a spray bottle to water a flower, but engineers design each mechanism and its control program~\cite{li2022roman}; in the opening scenario, by contrast, the agentic robot creates a sleeve for its own gripper in response to a household request, adapting an idle bottle at hand. This form of creation remains largely unexplored.

We argue that agentic robots can physically self-augment after deployment by creating, together with end users, removable external \emph{physical artifacts} tailored to their own bodies and to needs that arise in daily interaction. We call this view \emph{create-to-use}. Under it, the robot does not treat a new object as an unknown manipulation target to master post hoc: designing the artifact against its own body model gives it a starting point for using it. We say \emph{artifacts} rather than \emph{tools} or \emph{objects} to set creations designed for the robot apart from household objects already in the room.

We present this work as a position supported by an early proof-of-concept demonstration, in the spirit of exploratory prototyping~\cite{zamfirescu2021fake}. We make the following contributions:
\begin{enumerate}[leftmargin=1.3em, itemsep=1pt, topsep=2pt]
  \item We introduce the concept of physical self-augmentation via artifact creation, articulate three principles, and illustrate them in an envisioned scenario.
  \item We present an early proof-of-concept demonstration on a domestic service robot: a Creator Mode agent skill, with artifacts that were printed and mounted on the robot or checked on the robot model in simulation.
\end{enumerate}

\section{Physical Self-Augmentation via Artifact Creation}
\label{sec:concept}
We propose \emph{physical self-augmentation via artifact creation} as a way to extend deployed agentic robots by pairing external, removable \emph{physical artifacts} with matching behavioral updates, leaving internal hardware untouched. Here, ``self'' refers to the robot designing extensions for its own body, while fabrication and mounting can involve users. Creation spans design and realization: the robot designs the artifact from a user's need and refines it with the user, then has it fabricated or sourced through a channel it can reach, such as a home 3D printer or a user-approved order for parts. Keeping additions external and removable echoes a household study's observation that shared robot personalization should be easy to remove~\cite{sung2009pimp}; retrofit kits likewise attach to existing objects without altering their structure~\cite{mejiatrebejo2026peri}. Keeping creation explicit in the agent's workflow also lets it check designs against safety rules for both the household (safe shapes, materials, and motion near people) and the robot itself (staying within payload and sensing clearances). Sections~\ref{sec:situated}--\ref{sec:create-to-use} unpack this position through three principles.

\begin{figure*}[t]
  \centering
  \includegraphics[width=\textwidth]{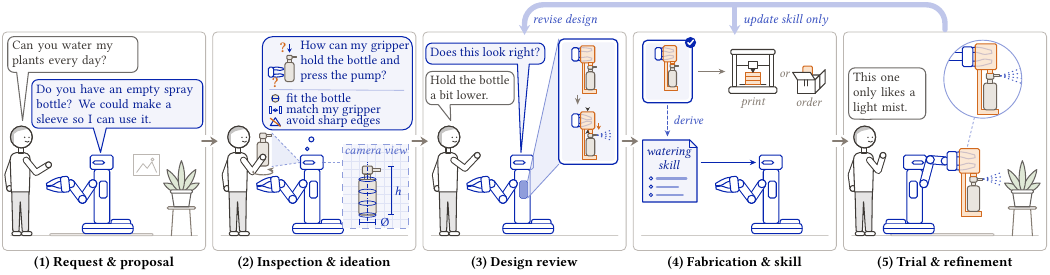}
  \caption{An envisioned scenario in which a domestic robot creates an artifact with a user to augment its own capabilities, shown in stages~(1--5) with plant watering as the example task. After a trial, the top arc returns to stage~(3) to revise the design, or to stage~(4) when only the skill needs updating.}
  \Description{An illustrated storyboard of the envisioned scenario, in which a domestic robot creates a spray-bottle sleeve with a person so that it can water plants, connected left to right by grey arrows. Panel 1: a person asks the robot to water the plants, and the robot asks whether there is an empty spray bottle so that it can make a sleeve. Panel 2: the person rotates the bottle in front of the robot; a camera-view inset shows the bottle with its height and diameter, and a thought bubble poses the core design question, how the gripper can hold the bottle and press its pump, beside a small sketch of the bare gripper next to the bottle with question marks at the bottle body and at the pump head, and below it lists constraints: fit the bottle, match the gripper, avoid sharp edges. Panel 3: the robot's chest screen shows an enlarged two-step view of the sleeve opening and then pressing the bottle's pump head to spray; the robot asks whether it looks right, and the person says to hold the bottle a bit lower. Panel 4: an arrow takes the confirmed design to a 3D printer labelled print or, as the alternative, to an open delivery box labelled order with the orange part inside, and a watering skill card derived from the same design goes to the robot. Panel 5: the robot holds the spray bottle in the printed sleeve and mists a plant while the person says that this plant only likes a light mist. An arc above the panels leaves panel 5 and forks above panel 4: one branch drops into panel 4, labelled update skill only, and the other continues back to panel 3, labelled revise design.}
  \label{fig:scenario}
\end{figure*}

\subsection{Situated Artifact Creation}
\label{sec:situated}
Artifact creation in everyday settings should be \emph{situated} in two respects. (i)~It should start from the situations of daily life, such as a request, an idle object at hand, or a wish to play, rather than from a predefined task or a failed attempt~\cite{ha2021fit2form,lin2025robotsmith,yang2026hardwarersi,fay2026l2d}. Prior studies report that people personalize domestic and companion robots to fit their homes and routines and to give the robot an identity~\cite{sung2009pimp,joshi2025accessories}. Drawing on these observations, we consider artifacts ranging from adapted household items for practical tasks (e.g., an empty spray bottle turned into a plant mister) to removable utility mounts on the robot's body (e.g., a side hanger) and playful artifacts for shared activities (e.g., a pinwheel mount). (ii)~The robot should design these artifacts for itself, from what it knows of its own body and capabilities (its reach, gripper, payload, and sensing), much as people improvise with the materials at hand and what their own hands can do. The artifact then reflects the robot's characteristics as much as the situation.

\subsection{Co-Creation with Users}
In homes, artifact creation calls for \emph{co-creation with users} rather than robot-only optimization or manual DIY modification. (i)~The two sides hold complementary capabilities: the robot's reasoning agent can design against its body model, check clearances and payload limits, and preview mechanisms, whereas users bring situated intent, household objects, aesthetic judgment, and hands-on mounting and inspection. (ii)~The user should keep control over what gets made: the robot explains and previews each proposal, and the user approves or revises it before anything is fabricated or ordered. Early HRI findings point the same way: a robot's proposals made without a rationale did not raise trust~\cite{suemitsu2026proactive}, and in a vignette survey, autonomy programmed by a third party lowered users' sense of agency~\cite{yang2025agency}. Creation therefore proceeds in rounds of proposal and review, not as a single handoff.

\subsection{Create-to-Use}
\label{sec:create-to-use}
Tailoring an artifact to both the robot's body and the user's goal means the robot can acquire the know-how to use it in tandem with creating it, in the home where the need arises. This complements approaches that learn to handle existing tools~\cite{swapbot2026}. Other work co-designs tools and control for predefined tasks~\cite{liu2023tool,lin2025robotsmith,gao2025vlmgineer,fay2026l2d,yang2026hardwarersi}. An agentic robot living in a home can instead create by itself in response to what a user needs in a given situation, so that both the artifact and its skill are personalized to that user and setting. The know-how covers (i)~operation: because the reasoning agent designs the artifact against its own body model, the mounting geometry and actuation mapping are available from the start; and (ii)~application: because it designs for a user's goal in a particular home, the task context is available too, so it can draft a task-level skill, not only a way to grasp or actuate the part. We call this an \emph{artifact skill}. For example, during design the agent can iterate on both the mechanism and its execution logic in simulation, drafting the artifact skill and updating its body model with the attached part before mounting, then refining the skill after trials.

\subsection{Envisioned Scenario}
Figure~\ref{fig:scenario} walks through these principles in one scenario; Section~\ref{sec:demo} presents a demonstration of the underlying workflow.

Creation starts from an everyday request: asked to water the houseplants every day, the robot proposes making a sleeve for a spray bottle the household no longer uses~(1) and works out how the sleeve could let its gripper both hold the bottle and press its pump, while fitting the bottle, matching the gripper, and avoiding sharp edges~(2). It previews on its screen how closing the gripper actuates the spray, and design and review repeat until the user approves~(3); nothing is made before then. The robot then has the part fabricated or sourced, here on a desktop 3D printer, and meanwhile derives the watering skill from the request and the design and tests it in simulation~(4). After the user mounts and inspects the part, the robot tries the skill~(5): it corrects the errors it can observe, and the user adds what it cannot perceive, for example that one plant only likes a light mist. Such feedback leads back to the design or the skill.

\section{Demonstration}
\label{sec:demo}
To ground the concept and the envisioned scenario, we built an early proof-of-concept demonstration on the Ecovacs Bajie (Fig.~\ref{fig:printed}a),\footnote{\url{https://www.ecovacs-tech.com/}} a domestic service robot with a wheeled base, a liftable torso, a 6-DoF arm with a two-finger gripper, RGB-D cameras, and a front display. Bajie connects to a companion PC that runs OpenClaw\footnote{\url{https://openclaw.ai}} with Claude Opus~5.5 as the robot's agent. The agent controls the robot's motion, sensing, speech, and display through its SDK, and uses software on the PC for modeling, simulation, rendering, and 3D printing.

\subsection{Creator Mode Agent Skill}
\begin{figure}[t]
  \centering
  \includegraphics[width=\columnwidth]{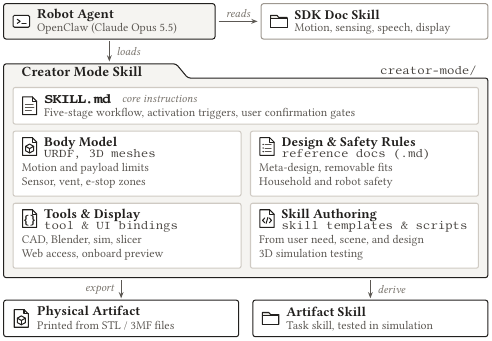}
  \caption{Architecture of the Creator Mode agent skill package and its runtime interfaces on Bajie.}
  \Description{A monochrome single-column schematic diagram with uniform file-type and folder icons. At the top, two boxes mark the existing setup: Robot Agent (OpenClaw, Claude Opus 5.5) with a terminal icon in a dark-outlined grey box, and a one-way arrow labeled reads from it to SDK Doc Skill (Motion, sensing, speech, display) with a folder icon in a grey-outlined white box. A downward arrow labeled loads points from Robot Agent into a folder-shaped container with a dark outline, whose tab reads Creator Mode Skill creator-mode/. Inside are five white cards with folded-corner file icons: a full-width card labeled SKILL.md (core instructions): Five-stage workflow, activation triggers, user confirmation gates; and four cards in a two-by-two grid: Body Model (URDF, 3D meshes; Motion and payload limits; Sensor, vent, e-stop zones) with a 3D-cube file icon; Design & Safety Rules (reference docs (.md); Meta-design, removable fits; Household and robot safety) with a checklist file icon; Tools & Display (tool & UI bindings; CAD, Blender, sim, slicer; Web access, onboard preview) with a braces file icon; and Skill Authoring (skill templates & scripts; From user need, scene, and design; 3D simulation testing) with a code file icon. Below the folder, two downward arrows labeled export and derive point to two dark-outlined output boxes: Physical Artifact (Printed from STL / 3MF files) with a cube icon, and Artifact Skill (Task skill, tested in simulation) with a folder icon.}
  \label{fig:creator-skill}
\end{figure}

On this setup, we implemented artifact creation as a \textbf{Creator Mode agent skill}\footnote{An \emph{agent skill} is a modular package of instructions, reference documents, and scripts that a reasoning agent loads on demand.} (Fig.~\ref{fig:creator-skill}), which the agent loads when an everyday request calls for a new artifact. The skill follows the workflow of Fig.~\ref{fig:scenario} and supports each principle in Section~\ref{sec:concept}: a body model, design rules, and safety rules let the agent design artifacts for its own body within safe limits; confirmation gates and previews on the robot's display keep design decisions with the user; and skill-authoring templates let the agent derive an artifact skill from the same design and test it in simulation.

\subsection{Example Artifacts}
\begin{figure}[t]
  \centering
  \includegraphics[width=\columnwidth]{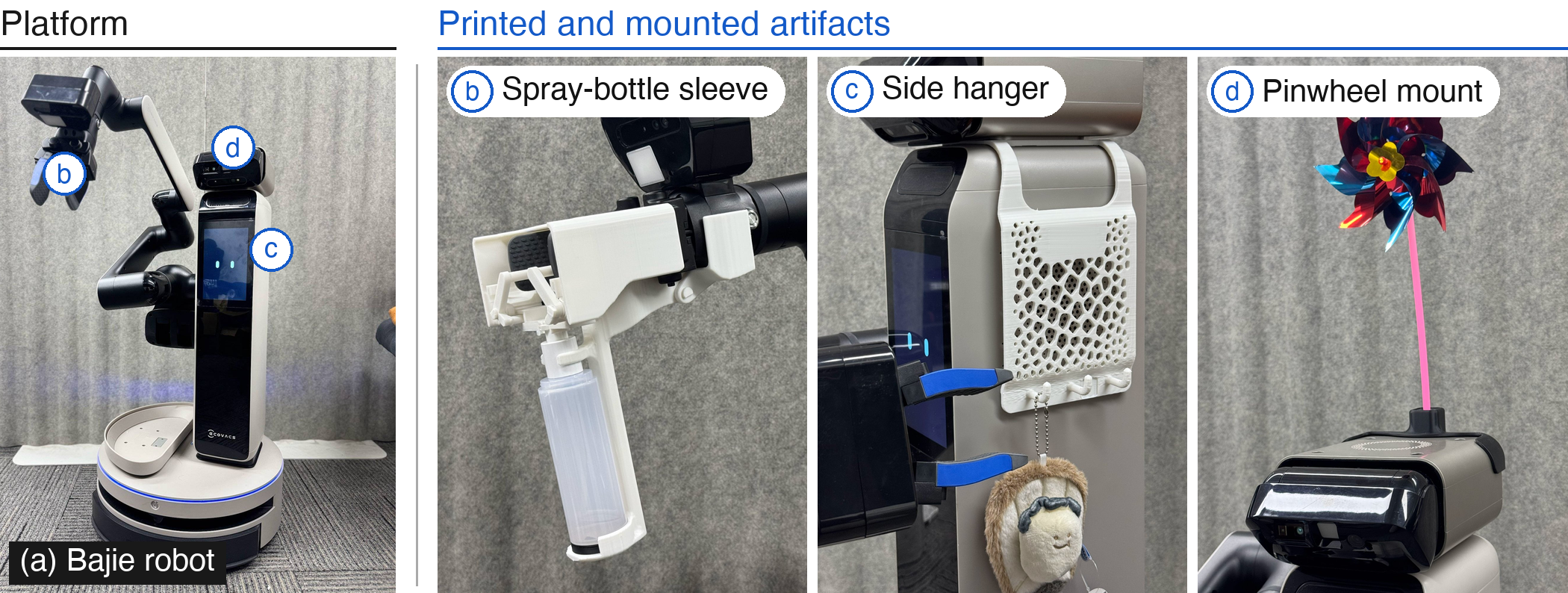}
  \caption{The Ecovacs Bajie platform~(a), with mounting sites marked, and the PLA artifacts that were 3D printed and mounted on it~(b--d).}
  \Description{Four photographs side by side in two groups. On the left, under the heading Platform and set off by a thin vertical line, (a) shows the whole Bajie robot without artifacts: a round wheeled base with a tray, a tall torso with a face display, a head with cameras, and a black arm with a two-finger gripper; blue circles labeled b, c, and d mark the gripper, the side of the torso, and the top of the head. On the right, under the heading Printed and mounted artifacts, three close-up photographs show the 3D-printed artifacts on the real robot: (b) a white spray-bottle sleeve holding a clear pump bottle on the gripper, (c) a white Voronoi-patterned side hanger hooked over the torso neck carrying a small plush toy, and (d) a black head-top mount holding a colorful pinwheel clear of the microphone ring.}
  \label{fig:printed}
\end{figure}

Following the Creator Mode workflow, we took the user's role and created artifacts with the agent for different parts of Bajie's body and different household needs. As the skill prescribes, creating an artifact took multiple rounds of interaction with the agent. Our part included, for example, showing the robot the setting and the objects involved, clarifying the need, giving feedback on its proposed designs, mounting the printed part and helping check its structure, and assisting in testing its use. The artifacts in Fig.~\ref{fig:printed}b--d were mounted on the robot without modifying it, and correspond to the kinds of artifacts in Section~\ref{sec:situated}. The spray-bottle sleeve~(b) adapts a household item: it turns finger closure into a press on a spray bottle's pump head, and from the same design the agent generated a \emph{watering skill} that works on the robot, controlling it to water plants. The torso side hanger~(c) uses the body as a utility mount, paired with a working skill for holding an item temporarily or carrying several in one trip. The head-top pinwheel mount~(d) is for family play, spinning as the robot drives without requiring a dedicated actuation skill. Following the body model and the safety rules documented in the Creator Mode skill, the agent designed the hanger and the pinwheel mount to leave the cooling vents and emergency-stop sensors uncovered.

\begin{figure}[t]
  \centering
  \includegraphics[width=\columnwidth]{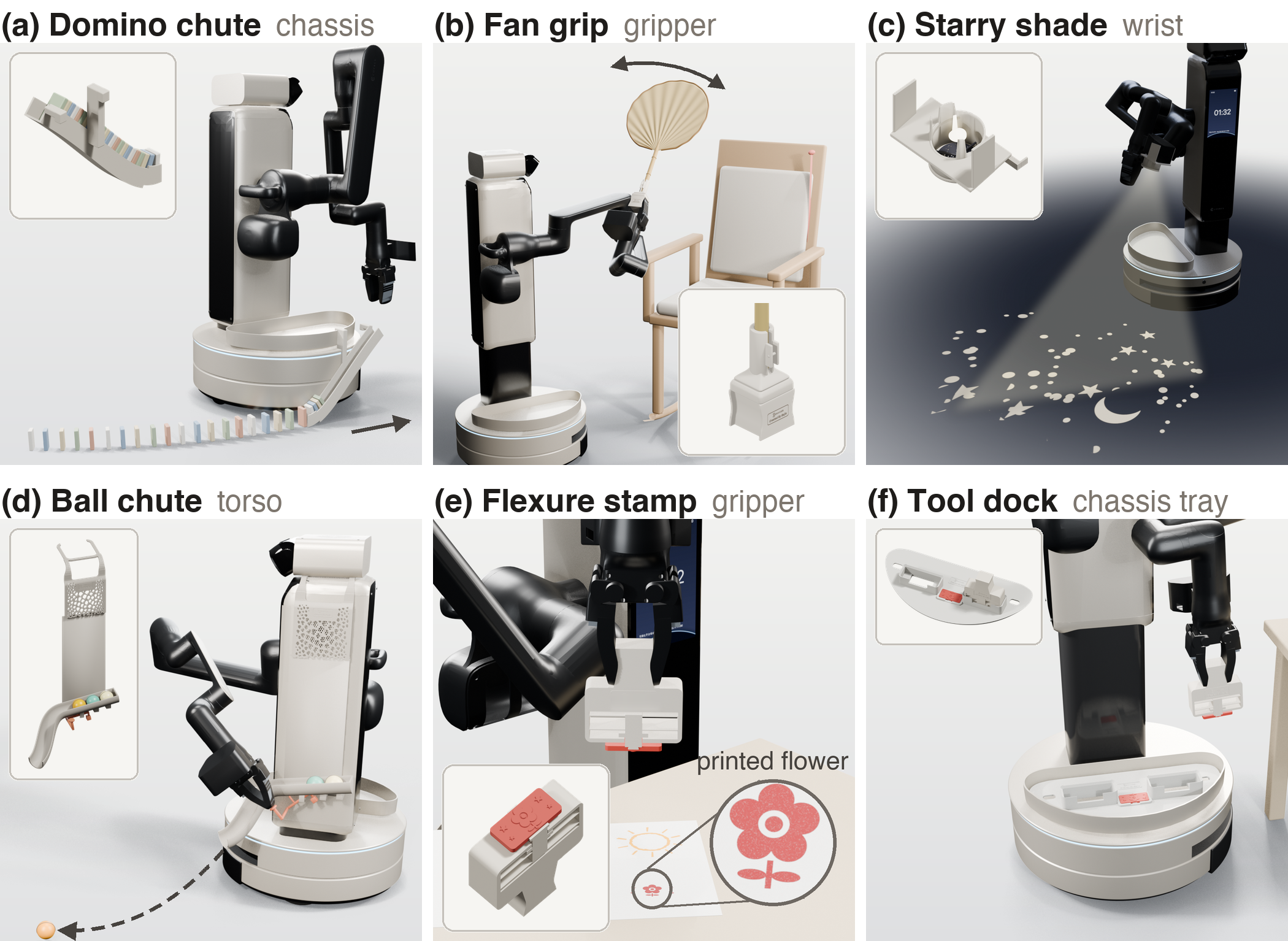}
  \caption{Further examples that are not yet printed, rendered on the robot model; an inset shows each artifact on its own.}
  \Description{A two-by-three grid of rendered frames. In each panel an inset card shows the artifact off the robot. (a) Side view of the robot driving to the right, with an arrow marking its direction; a chute hooked onto the chassis tray reaches the floor and leaves a line of pastel dominoes standing behind the robot; the inset shows the chute loaded with dominoes. (b) The robot facing a rocking chair and holding a palm-leaf fan through a printed grip, the handle tilted toward the seat, with a curved double arrow above the fan marking its swing; the inset shows the grip clamped around the bamboo handle. (c) A shade clipped onto the wrist camera, with a faint drawn light cone from the shade to stars and a crescent moon on the dark floor; the inset shows the shade as mounted, opening downward, with the star disc visible inside. (d) A wider view of the robot with a collar and side panel on the torso carrying a ball chute; the gripper presses the chute gate, two balls wait in the chute, and a dashed arrow runs from the chute outlet to a released ball on the floor; the inset at top left shows the whole part, from the neck collar down to the chute holding three balls. (e) A close-up from slightly above: the gripper fingers clamp the handle of the compliant stamp, lifted above a child's drawing with a printed red flower, with a circle enlarging the flower; the inset shows the stamp with the same flower in relief on its face. (f) A dock fitted into the D-shaped chassis tray while the gripper lifts the stamp from it; the inset shows the dock with the stamp parked in one slot.}
  \label{fig:simulated}
\end{figure}

We also created further examples for envisioned needs across members of the household (Fig.~\ref{fig:simulated}): a domino-laying chute~(a) for a child; a fan grip~(b) that lets the robot hold a palm-leaf fan firmly and fan a grandparent; a starry light shade~(c) for bedtime; a ball-rolling chute~(d) for playing with a pet; a flexure stamp~(e) for a child's drawings; and a tool dock~(f) on the chassis tray that keeps gripper attachments at hand. These have not yet been printed or given working artifact skills; we checked them on the robot model for reach and clearance.

\section{Conclusion}
\label{sec:conclusion}
We introduced \emph{physical self-augmentation via artifact creation}, in which a deployed agentic robot creates removable external artifacts for itself. This creation is situated in everyday needs and the robot's own body, proceeds through co-creation with users, and follows a \emph{create-to-use} view in which the robot drafts an artifact skill from the artifact's design. The demonstration on a domestic service robot produced printed and simulated examples for envisioned needs across different members of a household.

The demonstration does not yet run as a complete system. We will first complete the system design and then study how real households take part in creation: what they ask for, how they shape the robot's proposals, and how this co-creation changes the way they live with, relate to, and form expectations of robots in the home, for example when children co-create playful artifacts or older adults receive tailored care. Our artifacts so far are passive printed structures; ordering electronic components and standard modules from external fabrication or retail services would extend creation to electromechanical artifacts. This work also suggests that future domestic robots could have bodies designed to accept external artifacts. As robots come to extend their own bodies, user control over what gets made and built-in safety guardrails remain essential to protect both people and the robot.

\bibliographystyle{ACM-Reference-Format}
\bibliography{references}

\end{document}